\documentclass[aps,12pt,amsmath,amssymb,prd]{revtex4-2}

\usepackage{natbib}
\usepackage{graphicx}
\usepackage{xcolor}

\usepackage{hyperref}

\begin{document}

\title{Exclusive \texorpdfstring{$\rho$}{rho} and \texorpdfstring{$\phi$}{phi} vector meson production in \texorpdfstring{$\mathrm{p}$-$\mathrm{p}$}{pp} collisions: \texorpdfstring{\\}{ } An impact parameter dependent dipole model approach}

\author{Mittal Kumar}
\email{25rph002@nith.ac.in}

\author{Gaurav Thakur}
\email{25rph006@nith.ac.in}

\author{Neetika Sharma} 
\email{dr.neetika@nith.ac.in}
\affiliation{Department of Physics and Photonics Science,\\ National Institute of Technology, Hamirpur-177005, Himachal Pradesh, India}

\begin{abstract}
We investigate the exclusive diffractive vector meson production of $\rho$ and $\phi$ by employing holographic light-front meson wave functions, derived from the AdS/QCD approach developed by Brodsky and de Te\`ramond, in conjunction with the impact parameter-dependent color dipole model. We analyze the differential and total cross-sections, the ratio of longitudinal-to-transverse cross-sections, and flavor-dependent ratio of cross-sections of $\rho$ to $\phi$ for electroproduction data. Extending our analysis to high-energy hadron colliders, we predict the photoproduction cross-sections and rapidity distributions for $\rho$ and $\phi$ states in $\mathrm{p}$-$\mathrm{p}$  ultraperipheral collisions at center-of-mass energies $\sqrt{s} = 7, 8,$ and $13\text{ TeV}$. Our theoretical predictions demonstrate agreement with the HERA measurements from the ZEUS and H1 collaborations, as well as recent LHC measurements of ultraperipheral collisions from the CMS. This comprehensive agreement indicates that the  holographic light-front wave functions together with the impact parameter-dependent dipole model provides a  consistent and simultaneous description of light vector mesons production in describing small-$x$ exclusive processes at the HERA and the LHC.
\end{abstract}
\maketitle

 \section{Introduction} 
\label{intro}

Exclusive diffractive processes in electron–proton collisions, such as vector meson production (VMP) and deeply virtual Compton scattering (DVCS), provide important insights into the dynamics of Quantum Chromodynamics (QCD) in the small Bjorken-$x$ regime. At small values of $x$, the gluon density inside the proton increases rapidly due to successive gluon emissions, making nonlinear gluon recombination increasingly important and potentially leading to gluon saturation. Investigating this nonlinear regime is essential for understanding the fundamental dynamics of high-energy QCD and provides an important benchmark for modern experimental programs.

A detailed understanding of the spatial distribution and evolution of gluons inside the proton is essential for connecting the fundamental degrees of freedom of QCD with experimentally measurable observables. Exclusive processes complement inclusive deep inelastic scattering (DIS) by providing information about the proton's partonic structure while requiring the target proton to remain intact. They therefore offer valuable probes of the gluon distribution and its dependence on the resolution scale and transverse spatial coordinates \cite{Kowalski:2006hc}.

It is important to identify observables that can constrain nonlinear QCD evolution while disentangling saturation effects from the proton's transverse spatial profile and other corrections. This requires theoretical frameworks that consistently connect the underlying QCD dynamics to exclusive cross-sections through the interaction of the projectile with the proton and the subsequent formation of the observed final state. Comparing theoretical predictions with measurements across different reactions and kinematic regimes provides a means of assessing the consistency of these frameworks and their ability to describe the proton's internal structure \cite{Iancu_2004}.

Considerable progress has been made in describing high-energy exclusive processes using both collinear factorization \cite{Bauer:2001yt} and the color dipole formalism \cite{Nikolaev:1990ja, Mueller_1994}. In the hard-scattering regime, QCD factorization relates exclusive meson electroproduction to the target's parton distributions and the meson's distribution amplitude \cite{Collins_1997}. In contrast, the color dipole approach provides a particularly convenient framework for investigating high-energy dynamics and saturation effects at small-$x$. In this picture, a virtual photon fluctuates into a quark–antiquark $(q\bar{q})$ color dipole long before interacting with the gluon field of the target proton \cite{Iancu:2003ge}. The dipole subsequently scatters off the proton, producing the observed exclusive final state. This framework provides a natural description of nonlinear effects associated with high gluon densities and a systematic basis for resumming large logarithmic contributions proportional to \(\ln(1/x)\) \cite{Gelis:2010nm}. Recent theoretical developments have extended the description of exclusive processes to next-to-leading order (NLO), enabling more precise quantitative investigations of saturation effects in vector meson production \cite{Mantysaari:2023txb, Penttala:2024hvp}.

Within the color dipole formalism, the squared momentum transfer, $t$, is related by a Fourier transform to the impact parameter, which characterizes the transverse displacement between the dipole and the center of the target proton. Consequently, the $t$-dependence of the differential cross-section provides information about the transverse spatial distribution of the interaction \cite{Kowalski:2003hm,Watt:2007nr}. Measurements of exclusive processes over a broad kinematic range can therefore constrain both the evolution of the gluon distribution and the transverse spatial structure of the proton. Future high-energy facilities, particularly the Electron-Ion Collider (EIC) \cite{Accardi:2012qut} and the Large Hadron–Electron Collider (LHeC) \cite{LHeCStudyGroup:2012zhm,Goncalves:2020EICLHeC}, are expected to extend the kinematic range at small-$x$, thereby constraining  the gluon saturation and nonlinear QCD evolution, and the internal spatial structure of hadrons.

Despite the success of the color dipole formalism, incorporating the impact-parameter dependence of the dipole–proton scattering amplitude remains a significant challenge. Simplified formulations that neglect the impact-parameter dependence cannot adequately describe the nonuniform transverse distribution of gluons within the proton, whose density is generally higher near the center than at the periphery. An explicit treatment of this spatial dependence is therefore essential for describing the proton's tomography and developing a consistent framework for inclusive and exclusive diffractive processes. Incorporating impact-parameter dependence into saturation models is consequently an important refinement for improving their predictive power \cite{Kowalski:2003hm}.

Several phenomenological approaches to the dipole–proton scattering amplitude have been developed and successfully applied to describe HERA data. In the present work, we employ the impact-parameter-dependent $b$-CGC model \cite{Watt:2007nr}, which extends the Iancu–Itakura–Munier (IIM) model \cite{Iancu:2003ge} by incorporating an impact-parameter-dependent saturation scale. The $b$-CGC model interpolates between the BFKL-like dilute regime and the saturation regime, incorporating essential features of high-energy QCD evolution associated with the Balitsky–Kovchegov (BK) equation and the Jalilian-Marian-Iancu-McLerran-Weigert-Leonidov-Kovner (JIMWLK) framework \cite{Rezaeian:2013tka}.

Another widely used impact-parameter-dependent saturation model is the impact-parameter-dependent saturation model (IP-Sat), in which the dipole–proton scattering amplitude is constructed through the eikonalization of a gluon distribution evolved according to the Dokshitzer–Gribov–Lipatov–Altarelli–Parisi (DGLAP) equations. This construction incorporates multiple scattering effects and effectively resums contributions associated with higher-twist terms. Both the $b$-CGC and IP-Sat models have been successfully applied to DIS and diffractive processes \cite{Motyka:2008ac,Kowalski:2007rw,Kowalski:2008sa,Rezaeian:2012ji}, proton–proton collisions \cite{Levin:2010dw,Tribedy:2010ab,Kopeliovich:2007yva,Goncalves:2011aa}, proton–nucleus collisions \cite{Rezaeian:2011ia,Tribedy:2011aa}, and nucleus–nucleus collisions \cite{Goncalves:2022ret,Schenke:2024gnj} at RHIC and LHC energies. Nevertheless, a quantitatively reliable description of the impact-parameter dependence of the dipole–proton amplitude remains an active area of research.



The past decade has witnessed substantial progress in exploring the structure and dynamics of QCD using the  holographic light-front wavefunction (LFWFs) proposed by Brodsky and de T\'eramond \cite{Brodsky:2006uqa,Brodsky:2013ar}. These holographic LFWF in conjunction with the dipole model framework, has been successfully applied to the description of exclusive vector meson production. In particular, the production of $\rho$ and  $\phi$  mesons have been investigated within this framework, yielding good agreement with HERA measurements \cite{Forshaw:2012im,Ahmady:2016ujw}. Further supplementing the holographic light-front Schrodinger equation  with  longitudinal dynamics governed by the 't Hooft equation in (1+1)-dimensional QCD, improves the mass spectroscopy and Regge behaviour of light mesons \cite{Ahmady:2021lsh}. In our recent work, using the 't Hooft LFWF together with dipole model, we have successfully predicted the cross-section and rapidity distributions of differential scattering cross-section of ${\mathrm J/}{\psi}$ and $\psi(2S)$ states in proton-proton ultra peripheral collisions at center of  mass energy $\sqrt s$ = 7, 13 TeV and confronted our results with the HERA, LHC, and ALICE data \cite{Sharma:2023njj}. These successes demonstrate the effectiveness of dipole model approach and holographic LFWF in describing diffractive processes at small-$x$.  

In this work, we intend to employ the LFWFs together with the impact-parameter dependent color glass dipole model to confront the available data on diffractive $\rho$ and $\phi$ meson production. In particular, we intend to investigate the role of LFWFs in describing the exclusive  electroproduction cross-sections of $\rho$ and $\phi$ vector mesons. We  will use the best-fit parameter set for the $b$-CGC model, obtained from fits to the precise HERA inclusive DIS data \cite{Rezaeian:2012ji}. Furthermore, we present predictions for the  rapidity distributions of $\rho$ and $\phi$ mesons in $\mathrm{p}$-$\mathrm{p}$ ultra-peripheral  collisions (UPC), providing an additional probe of high-energy QCD dynamics and gluon saturation effects at small Bjorken-$x$. The rapidity dependence of these observables provides direct sensitivity to the gluon distribution over a broad range of $x$, enabling stringent test of saturation dynamics. Motivated by the recent ALICE, CMS, and LHC measurements of exclusive $\rho$ and $\phi$ in  $\mathrm {p}$-$\mathrm{Pb}$ and $\mathrm {Pb}$-$\mathrm{Pb}$ collisions at $\sqrt s_{NN}$ = 2.76, 5.02 TeV \cite{LHCb:2025fzk,CMS:2025lsm}, as well as the anticipated high-precision data from LHC Run 3, the proposed framework  aims to provide refined theoretical predictions for both diffractive vector meson production  and rapidity distributions, thereby enhancing our understanding of small-$x$ QCD dynamics.

This work is organized as follows. In section \textup{II}, we will introduce the formulation of the color dipole model and extend to  the impact parameter dependent $b$-CGC model. The  framework for the overlap representation of holography based LFWF used in this work are discussed in section \textup{III}. Predictions for the electroproduction cross-section, photoproduction cross-section and rapidity distribution for $\rho$ and $\phi$ states are presented in section \textup{IV}. Finally, the summary and conclusions are 
presented in section \textup{V}.

\section{ Exclusive vector meson production in the dipole model}

The dipole model framework provides a uniform description  for the Exclusive diffractive vector meson production (VMP) and deeply virtual Compton scattering (DVCS) processes for probing the small-$x$ structure of hadrons.  In the dipole picture, the scattering process proceeds in three stages. First, the incoming virtual photon fluctuates into a color dipole, $q\bar q$. Second, the dipole interacts with the target through gluon exchange. Finally, the quark-antiquark pair recombines to form either a vector meson or a real photon in the final state.  A key feature of the high-energy limit is that the  lifetime of the $q\bar q$ dipole is much longer than its interaction time with the target proton.

The largeness of center-of-mass energy ensures that the scattering amplitude for the diffractive process $\gamma^{*}  p \xrightarrow{}  V p$ with an exclusive final-state vector meson $V \sim$ ($\rho$, $\phi$, $J/\psi$), factorizes into the overlap of the incoming photon and final-state vector meson light front wavefunctions (LFWFs) and a dipole–proton scattering amplitude expressed as: 
 \begin{equation}\label{amp}
\small{ \Im \mathrm{m} \mathcal{A}_{\Lambda}\left(s, t ; Q^{2}\right) = 2 \sum_{h, \bar{h}} \int \mathrm{d}^{2} \mathbf{r} \int \mathrm{d} z \int \mathrm{d}^{2} \mathbf{b} \,  \Psi_{h, \bar{h}}^{\gamma^{*}, \Lambda}\left(r, z ; Q^{2}\right) 
\Psi_{h, \bar{h}}^{V, \Lambda}(r, z) e^{-i[\mathbf{b}-(1-z) \mathbf{r}] \cdot \boldsymbol{\Delta}} \mathcal{N}\left(x_{\mathrm{m}}, \mathbf{r}, \mathbf{b}\right)\,,
} 
\end{equation} 
where  $\mathbf{r}$ is the transverse separation of the dipole constituents, $z$ is the fraction of  photon's light-front momentum carried by the quark, $\mathbf{b}$ is the impact parameter separation between the proton and dipole, $t=-\boldsymbol{\Delta^{2}}$ denotes the square of transverse momentum lost by the outgoing proton, $Q^{2}$  is the virtuality of the incoming photon.   The overlap term $\Psi_{h, \bar{h}}^{\gamma^{*}, \Lambda}\left(r, z ; Q^{2}\right) \Psi_{h, \bar{h}}^{V, \Lambda}\left(r, z \right)$,  represents the probability amplitude for the incoming virtual photon and vector meson to fluctuate into a quark-antiquark dipole with quark helicities $h$ and $\bar{h}$. The index $\Lambda = L,T$ represents the longitudinal and transverse polarization states. The dipole-proton scattering amplitude $\mathcal{N}\left(x_{\mathrm{m}}, \mathbf{r}, \mathbf{b}\right)$ represents the amplitude for the scattering of a dipole on the proton.  The phase factor term $ e^{-i[\mathbf{b}-(1-z) \mathbf{r}] \cdot \boldsymbol{\Delta}} $  gives  contribution from the non-forward component of wave-functions.

The differential cross-section for the exclusive vector meson production in the final state can be expressed in terms of the imaginary part of scattering amplitude as:
\begin{equation}
\label{dsdt}
\frac{\mathrm{d} \sigma_{\Lambda}^{\gamma^{*} p \rightarrow V p}}{\mathrm{d} t} = \frac{1}{16 \pi} \left| \Im\mathrm{m} \mathcal{A}_{\Lambda}(s, t; Q^2) \right|^2 (1 + \beta^{2}) R^2_g\,,
\end{equation} 
where the factor $(1 + \beta^{2})$ takes into account the real part of the scattering amplitude, $\beta$ is the ratio of the real to imaginary parts of the scattering amplitude,
\begin{equation}
\beta = \tan\left( \frac{\pi \delta}{2} \right), \quad \text{with} \quad \delta \equiv \frac{\partial \ln \left( \mathcal{A}_{\Lambda}^{\gamma^{*} p \rightarrow V p} \right)}{\partial \ln(1/x)}.
\end{equation}
The factor $R_g$ accounts for the skewness effect, originating from the unequal light-front momentum fractions carried by the interacting gluons in the proton, and is given by \cite{Shuvaev:1999ce}
 \begin{equation}       R_g(\delta) = \frac{2^{2\delta+3}}{\sqrt{\pi}} \frac{\Gamma(\delta + 5/2)}{\Gamma(\delta + 4)}\,. \end{equation}
 The transverse and longitudinal contributions to the diffractive cross-section are obtained by integrating the differential cross-section given in Eq. \eqref{dsdt} over the momentum transfer $t$, yielding the total cross-section:$ \sigma = \sigma_{T}+\sigma_{L}$.

The dipole–proton interaction in the small-$x$ regime is described through the universal dipole forward scattering amplitude $\mathcal{N}(x_{\mathrm{m}},\mathbf{r},\mathbf{b})$, was originally proposed by Iancu, Itakura, and Munier, referred as the `IIM model' \cite{Iancu:2003ge}. 
The dipole-proton scattering amplitude is parametrized into two different kinematics regions. For the small dipole $(rQ_s\leq 2)$ the amplitude is governed by the perturbative BFKL equations and exhibits geometric scaling behavior. For the larger dipole sizes $(rQ_s > 2)$ the amplitude approaches the unitarity limit and is described by the Levin-Tuchin \cite{Levin_2000} solution to the BK equation. Accordingly, the dipole-proton scattering amplitude is parametrized as
\begin{equation} \mathcal{N}(x_m, r, b) = 
\begin{cases} N_0 \left( \frac{r Q_s}{2} \right)^{2 \left[ \gamma_s + \frac{\ln(2/r Q_s)}{\kappa_{\mathrm{BFKL}} \lambda \ln(1/x_m)} \right]}\,, & \text{for } ~~~~ r Q_s \leq 2 \\ 1 - \exp\left[ -\mathcal{A} \ln^2( \mathcal{B} r Q_s) \right] \,, & \text{for }~~~~ r Q_s > 2 \end{cases}
\label{Nxrb}
\end{equation}
where the energy evolution of the dipole-proton interaction is governed by the saturation scale $ Q_s \equiv Q_s(x) = (x_0/x_m)^{\lambda/2}$ GeV. For a  physically consistent scattering amplitude, we require the function $\mathcal{N}(x_m, r, b)$ and its first derivative to be continuous at $rQ_s = 2$, which leads to the following expressions:
\begin{equation}
\mathcal{A} = -\frac{(N_0 \gamma_s)^2}{(1 - N_0)^2 \ln(1 - N_0)} ,
 \quad
\mathcal{B} = \frac{1}{2} (1 - N_0)^{-\frac{1 - N_0}{N_0 \gamma_s}} \,.
\end{equation}

In the simplistic IIM dipole model, the dipole-proton scattering amplitude is assumed to be independent of the impact parameter measurements. Consequently, in the forward limit, the integration over the impact parameter can be simplified using the idea \begin{equation} 
2 \int {\mathrm d}^2 {\mathbf b}  \mathcal{N}(x_{\text{m}},\mathrm{r}, \mathbf{b}) = 2 \int {\mathrm d}^2 {\mathbf b}  \mathcal{N}(x_{\text{m}},\mathrm{r}) T(b)   = \sigma_0 \mathcal{N}(x_{\text{m}},\mathrm{r}) \label{sigma0}\,.\end{equation} 
In this way, the impact parameter dependence in Eq. \eqref{amp} can be treated as an overall normalization factor $\sigma_0$. All the  model parameters including the factor $\sigma_0$ can be obtained via a fit to DIS data on $F_2$ structure functions \cite{Ahmady:2016ujw}. 

Further, Watt, Motyka, and Kowalski  extended the dipole model by introducing an Gaussian $b$-profile of impact-parameter dependence in the amplitude,  referred as the $b$-CGC model \cite{Kowalski:2003hm,Watt:2007nr}. The dependence of the impact parameter into the  model is introduced through the saturation scale $Q_s(x,b)$ which now depends on the impact parameter as follows: \begin{equation} Q_s(x, b) = \left( \frac{x_0}{x} \right)^{\frac{\lambda}{2}} \left[ \exp \left( -\frac{b^2}{4\gamma_{s}B_{0}} \right) \right] \,.
\label{Qs}
\end{equation}

The profile function provides a phenomenological parametrization of the proton’s transverse structure rather than being uniquely determined by the BK equation. Its width parameter, $B_0$, controls the impact-parameter dependence of the dipole amplitude and is constrained by the measured \(t\)-dependence of exclusive diffractive processes. In the impact-parameter-dependent IIM model, $B_0$ replaces the parameter $\sigma_0$ used in the original IIM model. The value of $B_0$ is determined from the $t$-distributions of exclusive diffractive processes measured at HERA and is taken to be $B_{0} = 5.5$ GeV$^{-2}$ \cite{Rezaeian:2013tka}.

The $b$-CGC model simplifies high-energy QCD by reducing complex small-$x$ dynamics to a single saturation scale, $Q_s(x, b)$. By making $Q_s$ dependent on the impact parameter, the model incorporates the system's spatial profile while maintaining the characteristic geometric scaling of dipole model.  While both IP-Sat model and $b$-CGC model provide an excellent phenomenological description of HERA data and include saturation effects, though underlying dynamics of both are different. IP-Sat model is based on the DGLAP evolution whereas $b$-CGC model is motivated by the non linear small-$x$ evolution equations. So this is well suited for studying gluon saturation effects in exclusive VMPs which is the main focus of present work.

\section{Photon and vector meson Wavefunctions}
In this section, we present the photon and meson light-front wavefunctions (LFWFs) employed in the present work. Within the light-front formalism, the photon state is described through its fock-state decomposition, where the dominant contribution in the small-$x$ regime originates from the  $|q\bar{q}\rangle$ component. The photon LFWFs, $\Psi_{h,\bar{h}}^{\gamma,\Lambda}(r,z;Q^2)$, represent the probability amplitude for a photon with polarization $\Lambda = T,L$ to fluctuate into a quark–antiquark dipole with helicities $h$ and $\bar{h}$. These wavefunctions are calculated perturbatively within the framework of light-front quantum electrodynamics (QED) \cite{Forshaw:2003ki}. The normalized photon wavefunctions for longitudinal and transverse polarizations are expressed as:
\begin{eqnarray}
\Psi_{h,\bar{h}}^{\gamma,L}(r, z; Q^2) &=& \sqrt{\frac{N_c}{4\pi}} \delta_{h,-\bar{h}} e \, e_f 2z(1-z) Q \frac{K_0(\epsilon r)}{2\pi} \,, \nonumber \\
\Psi_{h,\bar{h}}^{\gamma,T}(r, z; Q^2) &=& \pm \sqrt{\frac{N_c}{2\pi}} e \, e_f \left[ i e^{\pm i\theta_r} (z \delta_{h\pm,\bar{h}\mp} - (1-z) \delta_{h\mp,\bar{h}\pm}) \partial_r + m_f \delta_{h\pm,\bar{h}\pm} \right] \frac{K_0(\epsilon r)}{2\pi} \,, \label{photon_T}
\end{eqnarray}
where $\epsilon^2 \equiv z(1-z)Q^2 + m_f^2\,,$ $e= \sqrt{4\pi\alpha_{em}}$ electronic charge, 
 $e_f$ is the effective charge  ($1/3$ for $\phi$ and $1/\sqrt{2}$ for $\rho$ meson),  and $\theta_r$ is the azimuthal angle between the vector $r$ and the x-axis in the transverse plane. $K_0$ are the modified Bessel function of the second kind, $m_f$ is the quark mass, and $N_c$ is number of colors.

On the other side, the vector meson LFWFs are intrinsically of non-perturbative origin. A widely used phenomenological approach for modeling the vector meson wavefunction was introduced in Refs. \cite{Forshaw:2003ki,Forshaw:2011yj,PhysRevLett.109.081601}, where the meson state is assumed to be predominantly described by a quark–antiquark ($|q\bar{q}\rangle$) fock-state configuration. Within this framework, the spin and polarization structures of the vector meson are taken to be analogous to those of the photon, while the non-perturbative dynamics are incorporated into the meson wavefunction through a phenomenological parametrization based on light front holography approach developed by Brodsky and de Te\'ramond. The vector meson LFWF is therefore restricted using an ansatz constrained by the normalization condition and other physical observables, such as the meson decay widths, Regge trajectories, and distribution amplitudes, etc. \cite{Forshaw:2012im}.

Explicitly, the helicity dependent vector meson  LFWF consisting of a spinor, scalar part, and an unknown non perturbative wavefunction are expressed as \cite{Forshaw:2012im, Ahmady:2016ujw}:
 \begin{eqnarray}
     \Psi^{V,L}_{h,\bar{h}}(r,z) &=&  \frac{1}{2} \delta_{h,-\bar{h}}  \bigg[ 1 +  \frac{ m_{f}^{2}-\nabla_r^{2} }{z(1-z)M^2_{V} } \bigg] \Psi_L(r,z) \,, \nonumber \\
     \Psi^{V, T}_{h,\bar{h}}(r,z) &=& \pm \bigg[  i e^{\pm i\theta_{r}}  ( z \delta_{h\pm,\bar{h}\mp} - (1-z)  \delta_{h\mp,\bar{h}\pm})  \partial_{r}+ m_{f}\delta_{h\pm,\bar{h}\pm} \bigg] \frac{\Psi_T(r,z)}{2 z (1-z)}\,.\label{MesonT} \end{eqnarray} 
The non-perturbative part of LFWF  $\Psi_{L,T}(r,z)$ can be modeled in various phenomenological ways. Most popular among them is simply by considering a Gaussian fluctuations in transverse space, referred to as the boosted Gaussian (BG) wavefunction \cite{Dosch:1996ss,Nemchik:1996cw, Forshaw:2003ki}. BG wavefunction provides a self-consistent description of the vector meson light-front structure, maintaining boost invariance and reproducing the appropriate short-distance behavior in the vanishing quark masses limit. It has been widely used to describe the cross-sectional data on vector meson production \cite{Rezaeian:2012ji,Rezaeian:2013tka} and UPCs at LHC energies  \cite{Bendova:2018bbb,Goncalves:2026lea}.

In this work, we intend  to use the  hadronic LFWF proposed by Brodsky and de Te\'ramond based on the AdS/QCD correspondence \cite{Brodsky:2006uqa}, referred as `BdT LFWF'. The generalized form of the non-perturbative components of the vector meson wave function after incorporating the quark mass contribution are expressed as:
\begin{equation} 
\Psi_{\Lambda}(r,z) = \mathcal{N}_{\Lambda} \, \sqrt{{z(1-z)}} \,\exp\left[-\frac{\kappa^2 z(1-z) r^2}{2}\right] \exp\left[-\frac{m_f^2}{2 \kappa^2 z(1-z)}\right]\,. 
\label{scalarwf}
\end{equation}
The polarization-dependent normalization constant $N_\lambda$ to be calculated using the following normalization condition:  \begin{equation} \sum_{h,\bar{h}} \int d^2\mathbf{r} \, dz \, \left| \Psi^{V,\Lambda}_{h \bar{h}}(r,z) \right|^2 = 1\,. \label{norm}
\end{equation}
For the sake of simplicity in the numerical analysis, we also define the overlap between the photon and vector meson wavefunctions, which appears in the calculation of the exclusive diffractive scattering amplitude in Eq. \ref{amp}, as follows: \begin{equation}(\Psi_V^*\Psi)_L = \sqrt{\frac{N_c}{4\pi}} \,e e_f\,  Q z(1-z) \frac{K_0(\epsilon r)}{2\pi} \left[ 1+ \frac{m_f^2-\nabla_r^2} {z(1-z)M_V^2} \right] \Psi_L(r,z), \label{overlapL} \nonumber \end{equation} \begin{equation} (\Psi_V^*\Psi)_T = \sqrt{\frac{N_c}{2\pi}} \,e e_f\, \frac{K_0(\epsilon r)}{2\pi} \left[ m_f^2 + \big(z^2+(1-z)^2\big)\partial_r^2 \right] \frac{\Psi_T(r,z)} {2z(1-z)} \,. \label{overlapT} \end{equation} 

BdT LFWFs when combined with the dipole model, have successfully described the diffractive $\rho$  and $\phi$  production cross- sections in comparison with the available HERA $ep$ collider data \cite{Forshaw:2012im,Ahmady:2016ujw}. Furthermore, these LFWFs incorporating longitudinal confinement dynamics have provided a successful description of the differential scattering cross-sections for exclusive ${\mathrm J/}\psi$ and $\psi(2S)$ electroproduction measured by the H1 and ZEUS collaborations, as well as the rapidity distributions and photoproduction cross-sections of ${\mathrm J/}\psi$ and $\psi(2S)$ states in proton–proton UPC at center-of-mass energies $\sqrt{s}=7$ and $13~\mathrm{TeV}$ \cite{Sharma:2023njj}. We will extend the previous analysis by employing the same LFWF formalism and incorporating the impact-parameter dependence of the dipole scattering amplitude to investigate the cross-section data for $\rho$ and $\phi$ production.

\section{Numerical Results and Discussions}

Having established the impact-parameter-dependent dipole formalism and the light-front wavefunctions of vector mesons, we now discuss the various input parameters used to calculate the exclusive diffractive production cross-sections of $\rho$ and $\phi$ mesons. To investigate the role of the saturation scale in dipole models, we systematically compare the predictions of the $b$-CGC and IIM models for several key observables. The $b$-CGC parameters are taken from fits to HERA data \cite{H1:2009pze}, while those of the IIM model are adopted from Ref. \cite{Ahmady:2016ujw}. Both models have been successfully applied to inclusive DIS, vector-meson production (VMP), and deeply virtual Compton scattering (DVCS) \cite{Rezaeian:2013tka, Ahmady:2016ujw}. The adopted parameter values are summarized in Table \ref{all_parameters}.

\begin{table}[ht]
\centering
\begin{tabular}{l c c l}
\hline\hline
Parameter (unit) & $b$-CGC & IIM  Model \\
\hline
$m_{u,d}$ (GeV)               & $0.001$ & $0.001$  \\
$m_s$ (GeV)                   & $0.001$ & $0.001$ \\
$B_{\mathrm{0}}$ (GeV$^{-2}$) & $5.5$ & ---  \\
$\gamma_s$                    & $0.6492$ & $0.76$ \\
$N_0$                         & $0.3658$ & $0.7$ \\
$x_0$                          & $6.9\times10^{-4}$ & $6.2\times10^{-5}$  \\
$\lambda$                      & $0.2023$ & $0.236$  \\
$\sigma_0$ (mb)                & --- & $21.6$  \\
$\kappa_{\mathrm{BFKL}}$ (GeV)   & $9.9$ & $9.9$  \\
\hline\hline
\end{tabular}
\caption{Parameters of the $b$-CGC and IIM model obtained from fits to HERA DIS data in the kinematic region $x \leq 0.01$, with $Q^2 \in [0.75,,650]~\mathrm{GeV}^2$ \cite{Ahmady:2016ujw} and $Q^2 \in [0.045,,45]~\mathrm{GeV}^2$ \cite{Rezaeian:2013tka}.}
\label{all_parameters}
\end{table}

For the vector meson wave function, we use the AdS/QCD holography inspired light-front form of the BdT LFWFs given by Eqs.  \eqref{scalarwf} and \eqref{overlapT}. To ensure consistency between the IIM and $b$-CGC frameworks, we use the same value of the LFWF confinement scale parameter $\kappa \approx 0.54$ GeV in both models. This choice is motivated by the fact that several other approaches, including the light-front holographic approach supplemented with longitudinal confinement dynamics in the light-front Schro\"dinger equation encoded through the ’t Hooft equation in (1+1)-dimensional QCD at large $N_c$, as well as $\chi^2$ minimization of the HERA $e$-$p$ DIS data, yield consistent value of the confinement parameter \cite{Forshaw:2012im}. In addition to the $\kappa$, the light quark mass ($m_f$) acts as an infrared regulator and plays an important role in the description of VMPs. We have used the same set of values for the light quark masses too in both the approaches.  This choice of parameters have been widely employed and provide a reasonable description of the spatial distribution of the quark–antiquark pair inside the vector meson.

\begin{figure}[ht]
\centering
  \includegraphics[width=0.49\textwidth]{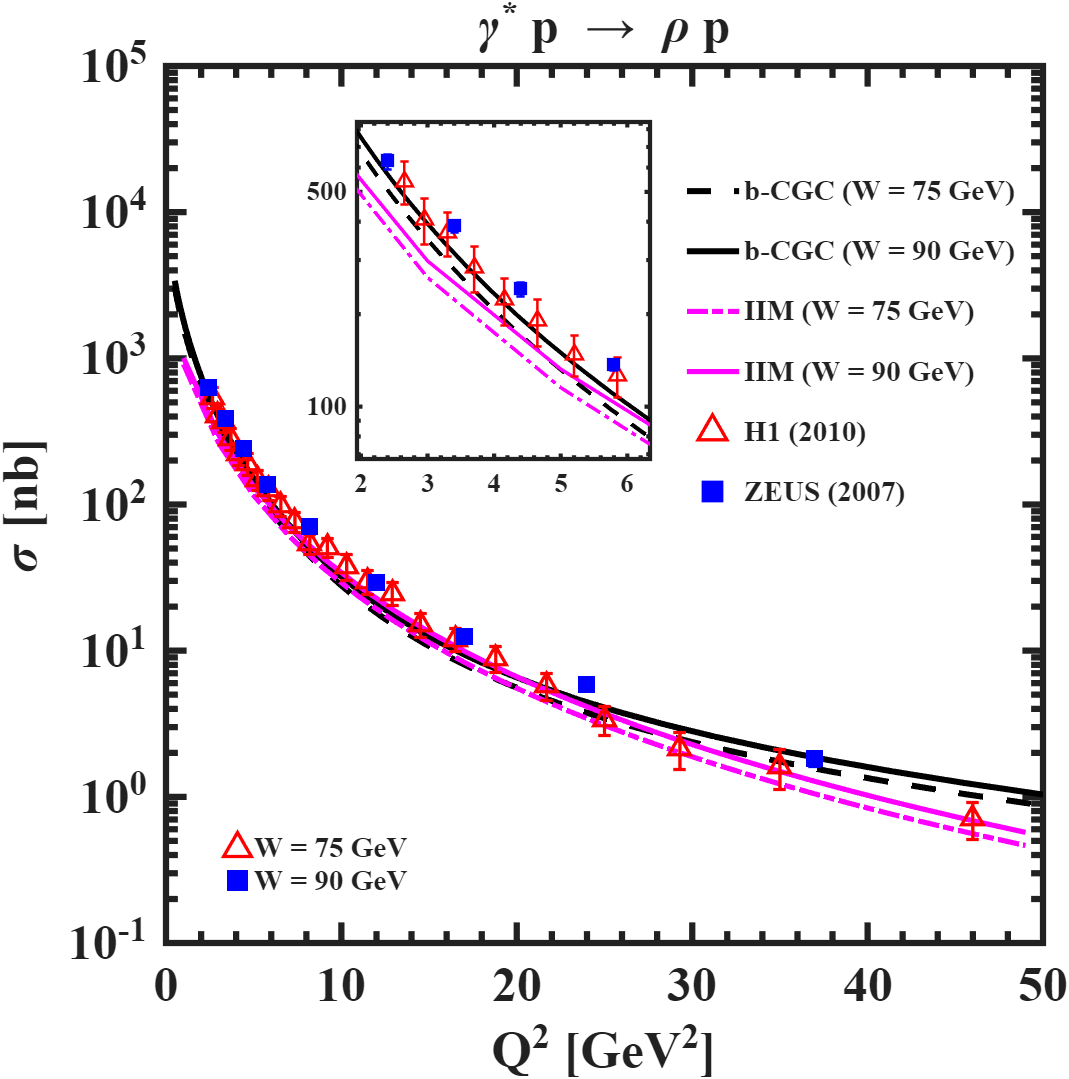}
 \includegraphics[width=0.487\textwidth]{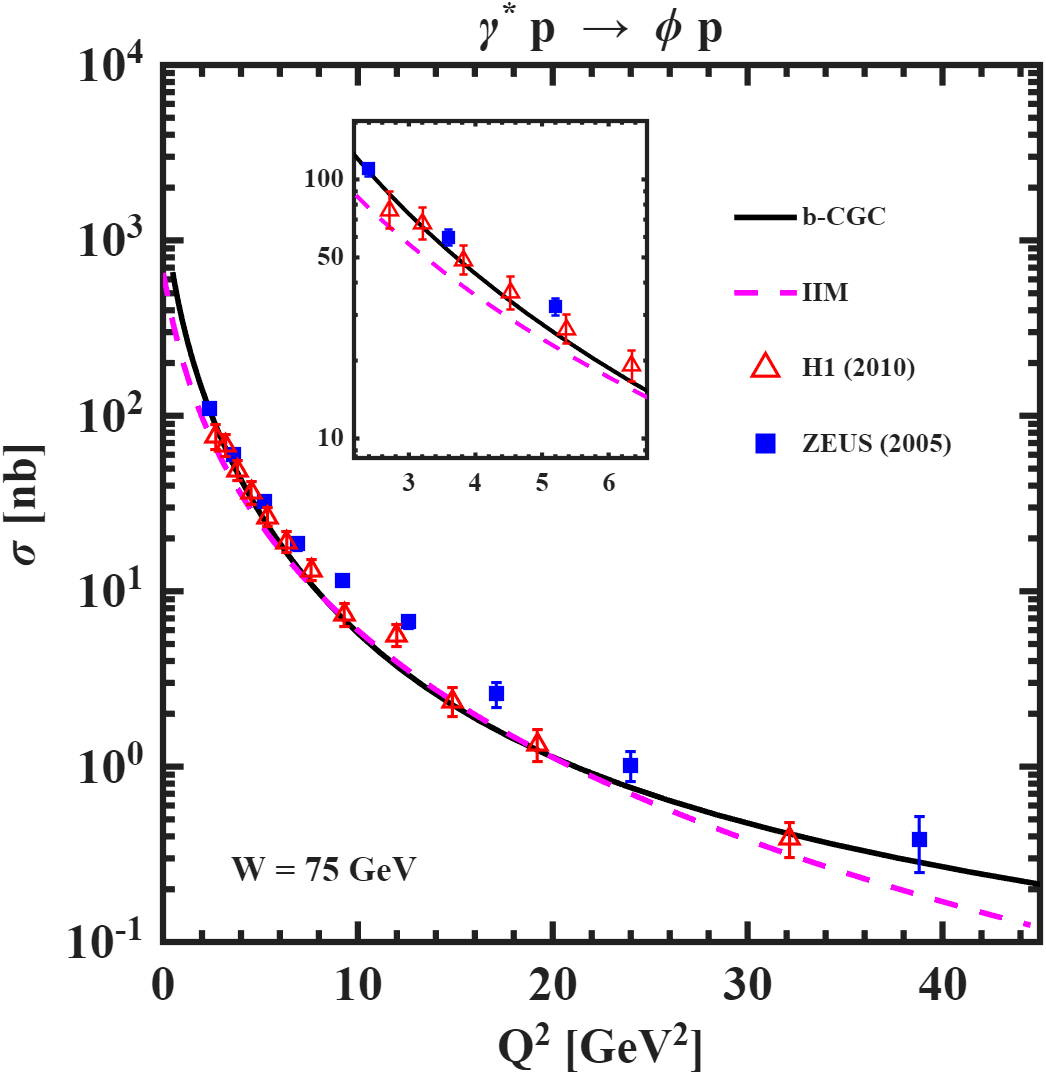}
    \caption{ Vector meson cross-section predictions in the  $b$-CGC and IIM models as a function of $Q^2$ at $W=75(90)$ GeV for exclusive  $\rho$ and $\phi$ electroproduction  compared with the available experimental data from the H1 and ZEUS collaborations \cite{ZEUSrho,ZEUSphi,H1rhophil}.}
    \label{sigmaq2}
\end{figure}

We now present the predictions obtained by combining the holographic light-front wave function (LFWF) with the $b$-CGC and IIM dipole models to investigate the energy dependence of exclusive diffractive scattering cross-sections. In Fig.~\ref{sigmaq2}, we present the  predictions for total cross-sections for exclusive $\rho$ and $\phi$ meson electroproduction as functions of the photon virtuality $Q^2$ (GeV$^2$). The predictions are compared with the available H1 and ZEUS data at fixed center-of-mass energies of $W=75$ and $90$ GeV for $\rho$ production and $W=75$ GeV for $\phi$ production \cite{ZEUSrho,ZEUSphi,H1rhophil}.

Both models predict a decrease in the cross-sections with increasing $Q^2$, in agreement with experimental observations. This suppression arises because higher photon virtualities probe smaller dipole sizes, resulting in weaker interactions between the color dipole and the proton. The IIM and $b$-CGC models exhibit similar $Q^2$ dependence over the range considered, with our predictions showing better agreement with the H1 data.
It is worth noting that the ZEUS measurements  were initially approximately to be $20\%$ higher than the H1 results. However, an improved estimate of the proton-dissociative background in the ZEUS analysis can further reduce this discrepancy, bringing the results into agreement with H1 within experimental uncertainties \cite{H1:2009pze}.

\begin{figure}[ht]
\centering
    \includegraphics[width=0.47\textwidth]{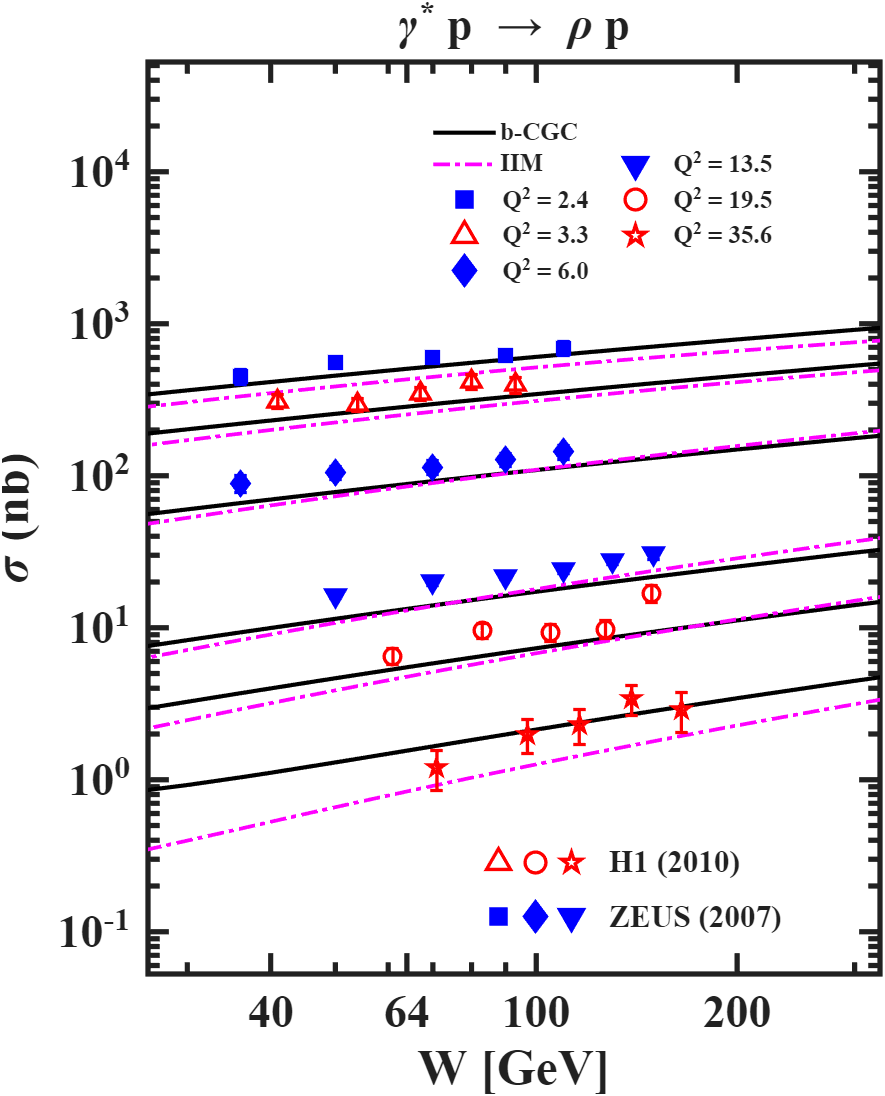}
    \includegraphics[width=0.48\textwidth]{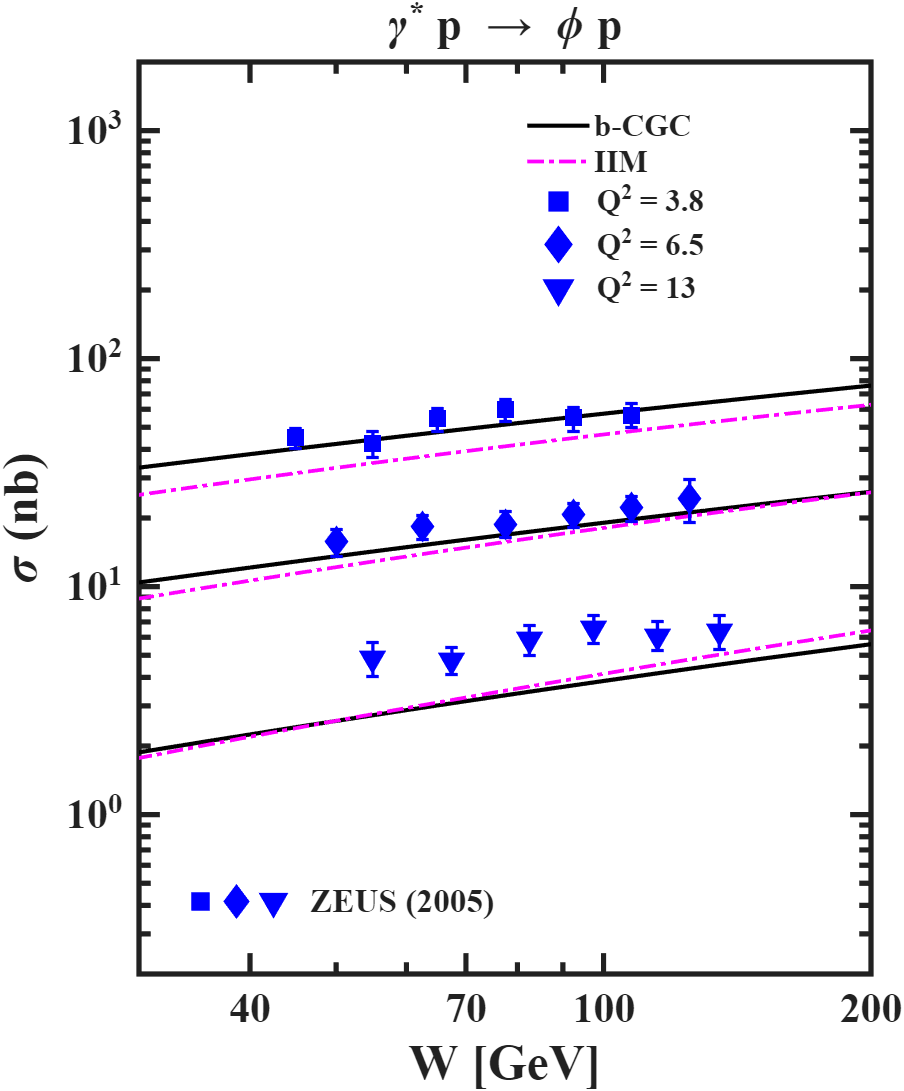}
    \caption{Vector meson cross-section as a function of $W$ for exclusive $\rho$ and $\phi$ electroproduction data compared with the experimental data from H1 and ZEUS collaboration \cite{ZEUSphi,ZEUSrho,H1rhophil}. The solid and dashed lines denote the predictions obtained from the $b$-CGC and IIM models, respectively.}
    \label{sigmaW}
\end{figure}

The $W$ dependence of the total cross-sections for exclusive $\rho$ and $\phi$ electroproduction is presented in Fig.~\ref{sigmaW} for different $Q^2$ bins, together with the measurements from the H1 and ZEUS collaborations. Both the $b$-CGC and IIM models, reproduce the overall energy dependence of the measured cross-sections reasonably well for both vector mesons.  In general, the $b$-CGC predictions exhibit better agreement with the data in several kinematic bins for both $\rho$ and $\phi$ electroproduction. The $b$-CGC model generally reproduce the measured energy dependence at lower and intermediate $Q^2$, but some deviations are visible, particularly in the higher-$Q^2$ bins for $\phi$ meson, where the theoretical predictions tend to lie below the ZEUS measurements \cite{ZEUSphi}.  The enhanced sensitivity at higher $Q^2$ arises from the increased contribution of small-size dipoles, making the cross-section more sensitive to the short-distance behavior of the dipole amplitude, the quark masses, and the scale evolution of the proton's gluon distribution.

\begin{figure}[ht]
\centering 
    \includegraphics[width=0.46\textwidth]{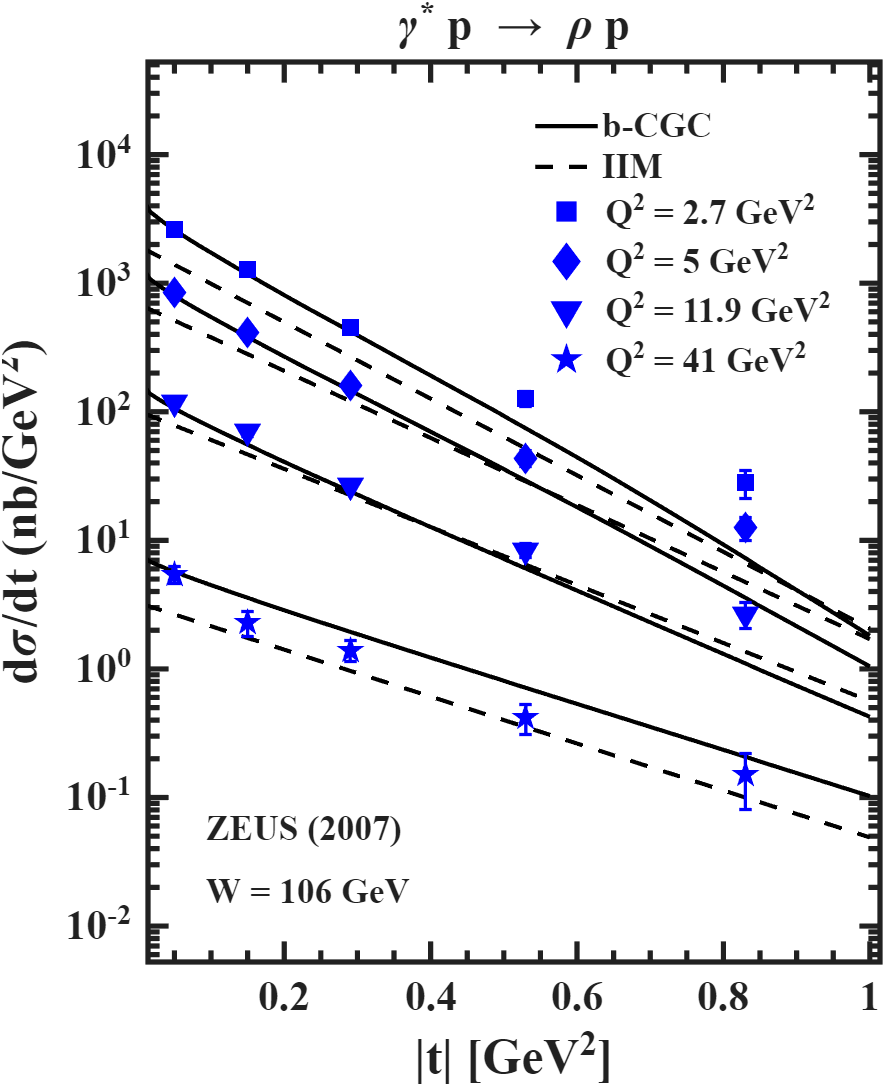}
    \includegraphics[width=0.51\textwidth]{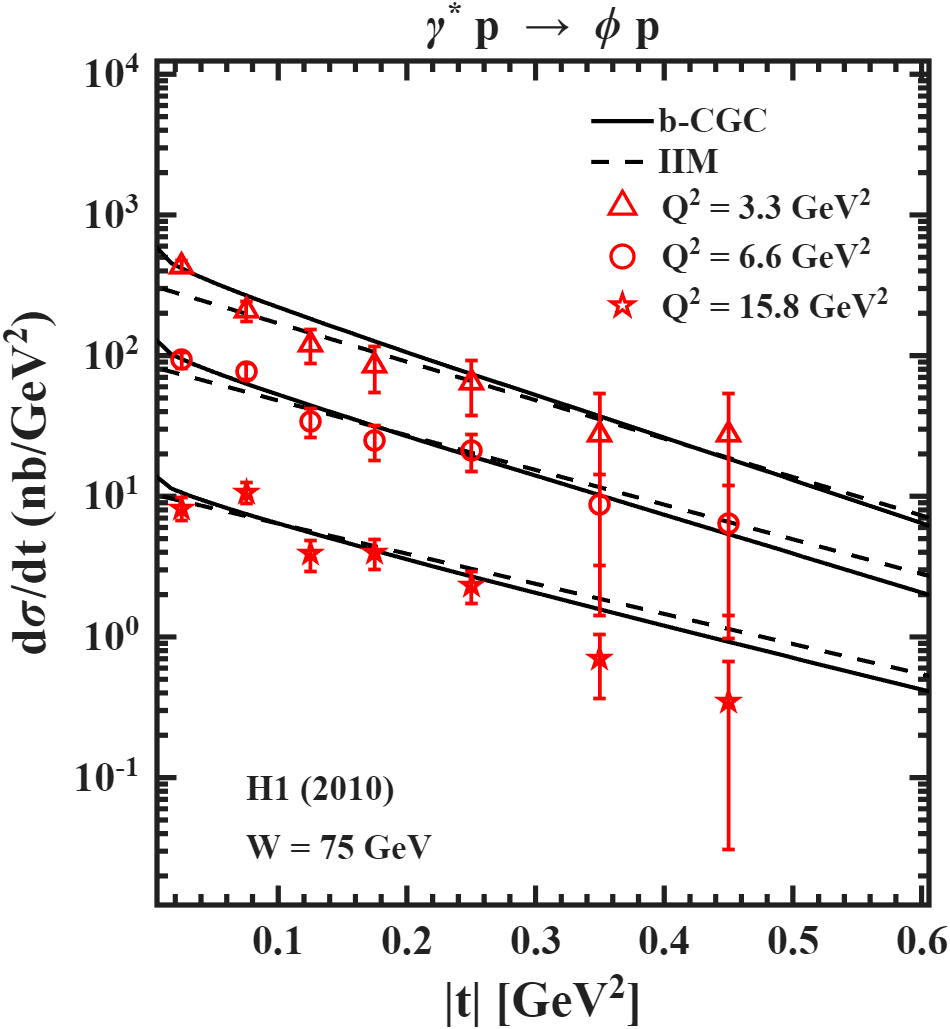}
    \caption{ Differential scattering cross-section as functions of $|t|$ for exclusive $\rho$ and $\phi$ electroproduction data compared with the available experimental data from the H1 and ZEUS collaborations \cite{ZEUSrho,H1rhophil}. The solid and dashed lines denote the predictions obtained from the $b$-CGC and IIM models, respectively. }
    \label{dsdt1}
\end{figure}

In Fig.~\ref{dsdt1}, we compare the electroproduction predictions of the  $b$-CGC model and IIM model for the differential scattering cross-section as a function of $|t|$ at fixed  $W=106~(75)$ GeV for $\rho$ and $\phi$ mesons, respectively. The theoretical predictions are confronted with the available H1 and ZEUS measurements for different values of $Q^2$ and overall show good agreement with the experimental data \cite{ZEUSrho,H1rhophil}. In the IIM framework, the impact-parameter dependence is introduced through the profile function $T(b)$ appearing in Eq.~\eqref{sigma0}, expressed as \cite{Kowalski:2006hc}
\begin{equation} T(b)=\frac{1}{2\pi B_D}\exp\left[-\frac{b^2}{2B_D}\right], \label{tb} \end{equation}
where $B_D$ represents the diffractive slope parameter, determined from fits to the differential scattering cross-section data. The two-dimensional Fourier transform of Eq.~\eqref{tb} with respect to the impact parameter $b$ leads to an exponential dependence of the differential cross-section on the momentum transfer $t$. Thus, the $t$-dependence can be written as
\begin{equation}  \frac{\mathrm{d} \sigma_{\Lambda}^{\gamma^{*} p \rightarrow V p}}{\mathrm{d} t} = \left. \frac{\mathrm{d} \sigma_{\Lambda}^{\gamma^{*} p \rightarrow V p}}{\mathrm{d} t}  \right|_{t=0} \exp(-B_D|t|), \label{dsigmadt} \end{equation} 
where the diffractive slope parameter is taken in the form \begin{equation} B_D= N\left[ 14.0\left(\frac{1~\mathrm{GeV}^2}{Q^2+M_V^2}\right)^{0.2}+1 \right], \label{Bslope} \end{equation}
with $N=0.55~\mathrm{GeV}^{-2}$, as determined from the phenomenological analysis of the experimental data \cite{ZEUS:2022sxn}. 

The close agreement between the two models at small $|t|$ can be attributed to their ability to describe the overall transverse structure of the proton, together with the constraints imposed by saturation dynamics and the vector-meson wave functions. In the IIM model, the phenomenological diffractive slope through a profile function approximates the impact-parameter dependence incorporated explicitly in the $b$-CGC model. However, as shown in Fig.~\ref{dsdt1}, the agreement with the experimental data deteriorates at larger $|t|$. Since $|t|\simeq \Delta^2$, larger momentum transfers probe finer details of the proton's transverse spatial structure, making the differential cross-section more sensitive to the specific impact-parameter dependence of the dipole amplitude.

\begin{figure}[ht] 
\centering
 \includegraphics[width=0.4\textwidth]{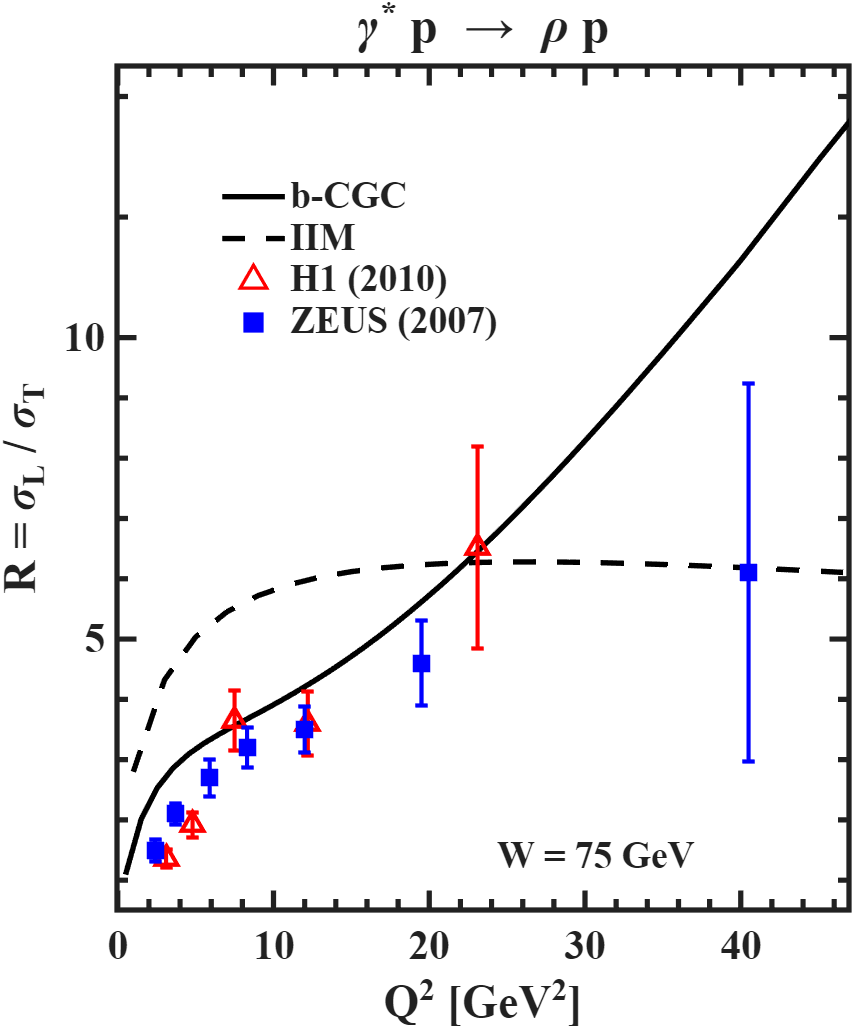}
 \includegraphics[width=0.4\textwidth]{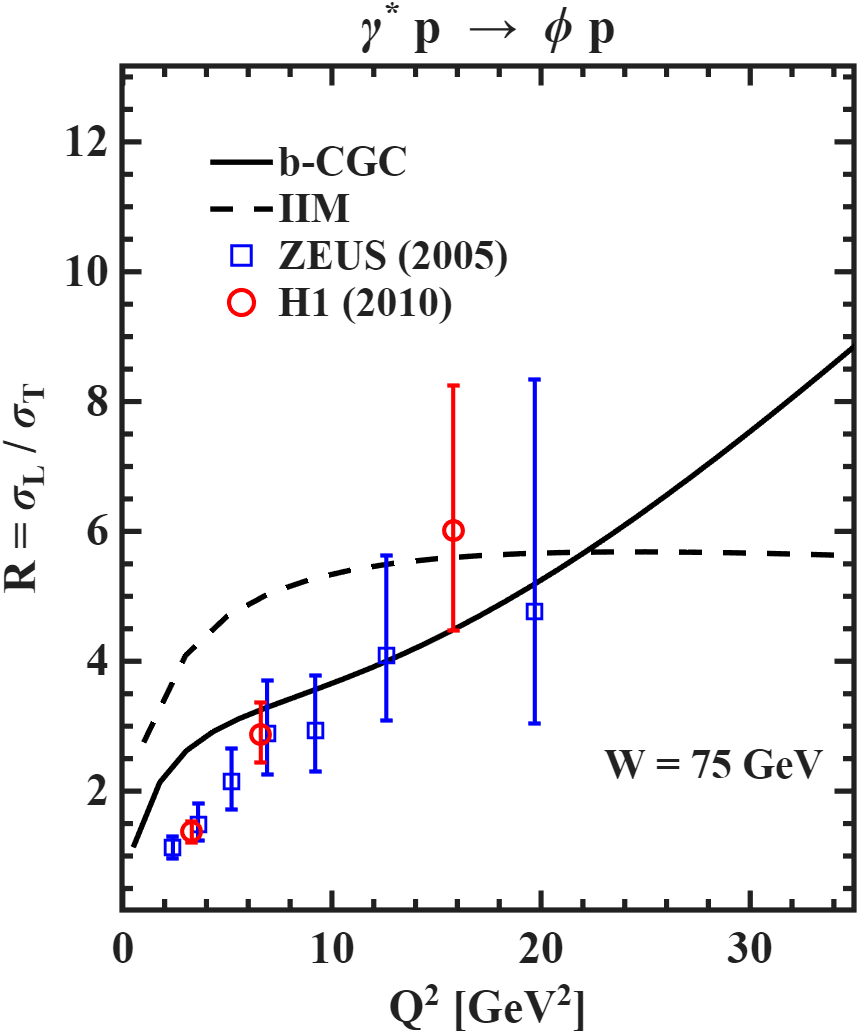}
    \caption{Ratio of longitudinal to transverse cross-section for $\rho$ and $\phi$ vector mesons as a function of $Q^2$ at $W=75$ GeV compared with the H1 and ZEUS data \cite{ZEUSphi,ZEUSrho,H1rhophil}. The solid and dashed lines denote the predictions obtained from the $b$-CGC and IIM models, respectively.}
    \label{Ratio}
\end{figure}

We further investigate the ratio of longitudinal to transverse cross-sections, $R=\sigma_L/\sigma_T$, for exclusive $\rho$ and $\phi$ electroproduction as a function of $Q^2$ at $W=75$ GeV, as shown in Fig.~\ref{Ratio}. The $b$-CGC model provides a significantly improved description of the available H1 and ZEUS data compared to the IIM model predictions \cite{ZEUSphi,ZEUSrho,H1:2009pze}. The stronger rise of $R$ predicted in the $b$-CGC model compared to the IIM model indicate the increasing dominance of the longitudinal contribution at higher photon virtualities due to the reduced transverse size of the interacting dipole. This agreement could be further improved through a more precise treatment of the relative longitudinal and transverse production amplitudes via the the vector-meson wave function. A useful next step would be to constrain these contributions using polarization-separated cross-section data and examine the resulting ratio within an alternative dipole model, such as, IP-Sat model \cite{Rezaeian:2013tka}. 

\begin{figure}[ht]
\centering
 \includegraphics[width=0.4\textwidth]{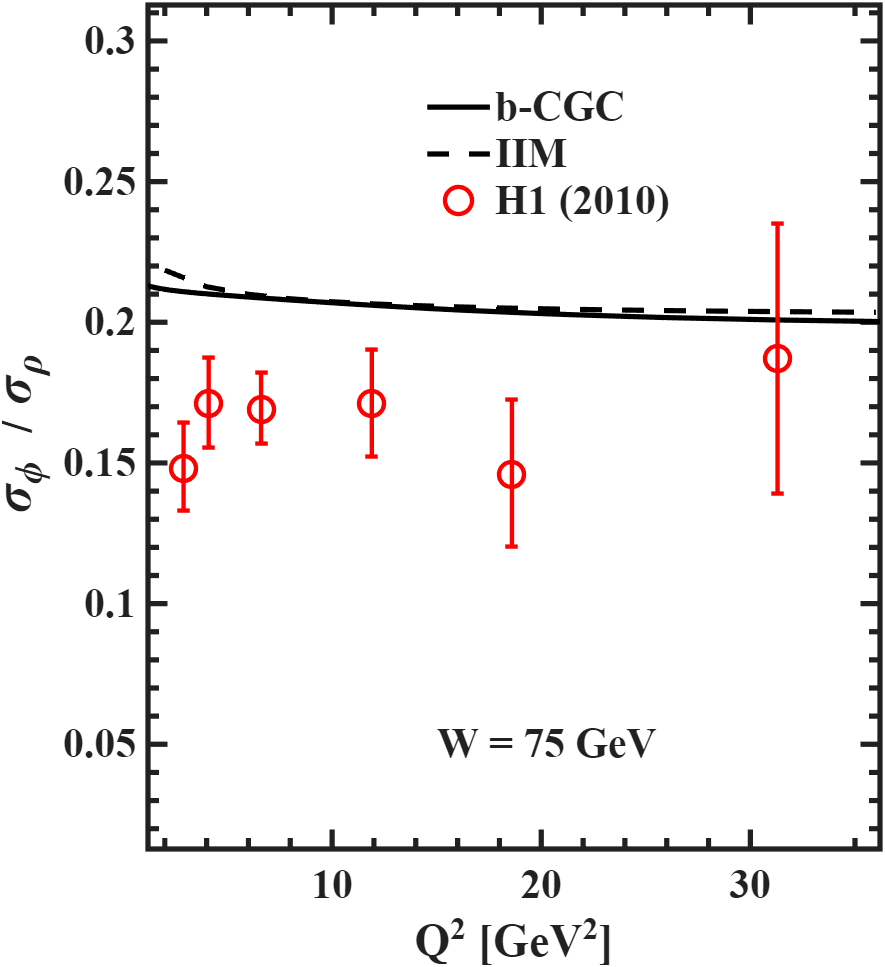}
    \caption{  The ratio of  vector meson cross-sections, $\sigma_\phi/\sigma_\rho$, as a function of $Q^2$ at $W=75$ GeV, compared with the H1 data \cite{H1rhophil}. The solid and dashed lines represent the predictions of the $b$-CGC and IIM models, respectively.}
    \label{rhophi}
\end{figure}

In Fig.~\ref{rhophi}, we present the $Q^2$ dependence of the cross-section ratio  $\sigma_{\phi}/\sigma_{\rho}$ at $W=75$ GeV, calculated using the IIM and $b$-CGC models and compared with H1 data~\cite{H1rhophil}. Both models predict a nearly constant ratio that slightly overestimates the H1 measurements. Since the same current quark masses and holographic wave function parameters are assumed for both mesons in our calculations, the ratio is primarily determined by the squared effective electric-charge ratio, $e_s^2/e_{u,d}^2=0.22$.  However, the heavier $s \bar s$ configuration of the $\phi$ meson may lead to a smaller typical dipole size and, consequently, a weaker interaction with the proton. Accounting for  the heavier quark mass contribution and polarization separated vector meson wavefunctions could further improve $\phi$ production relative to $\rho$ production and  give better agreement with experimental measurements.

Having discussed the electroproduction results at finite photon virtuality $Q^2$, we now turn to the exclusive photoproduction case. In photoproduction, the incoming photon is real $(Q^2=0)$, and therefore only the transverse component of the photon–meson overlap wavefunction contributes. The study of photoproduction provides a complementary test of the impact parameter dependent dipole model framework and the LFWFs in a different kinematic regime. 

\begin{figure}
 \centering
    \includegraphics[width=0.45\linewidth]{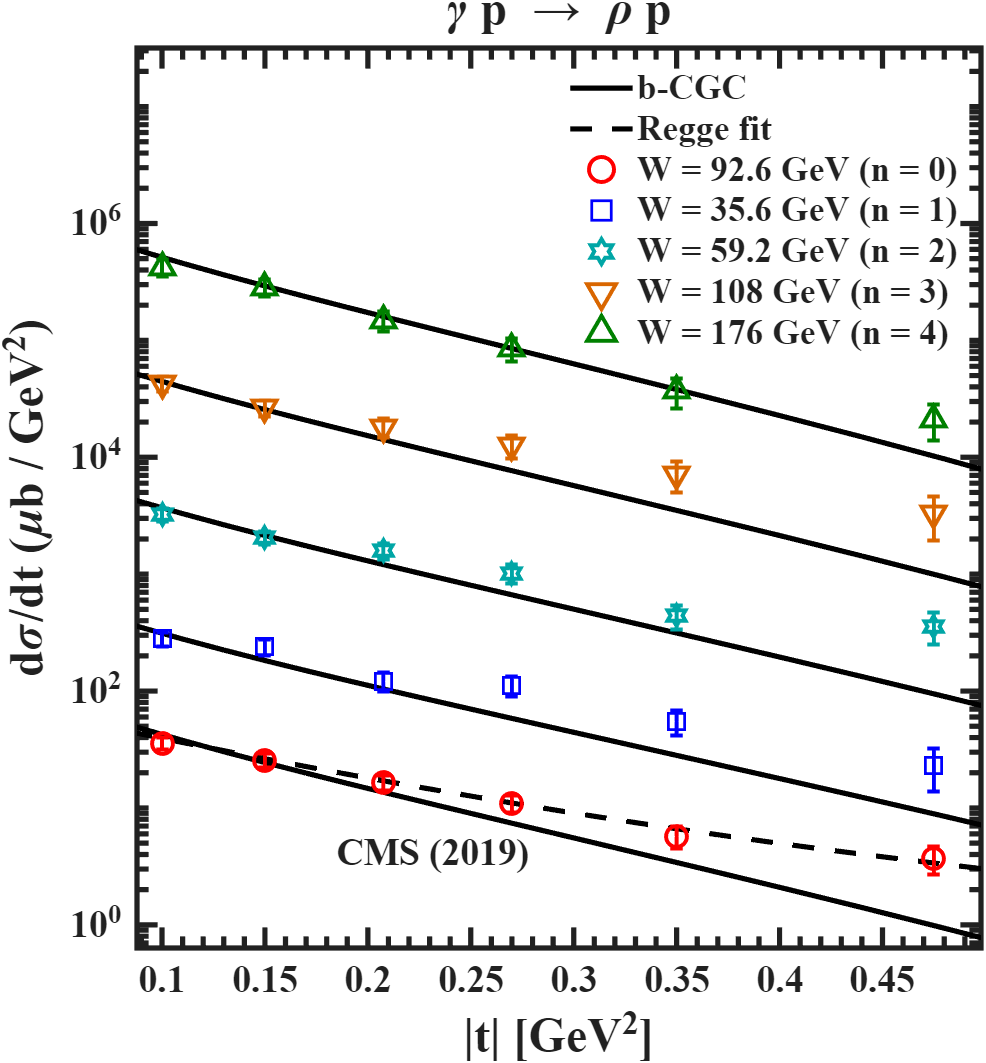}
   \caption{Differential scattering cross-section as a function of \protect$|t|\protect$ for \protect$\rho\protect$-meson photoproduction at different values of \protect$W\protect$, compared with the CMS measurements \cite{CMS:2019awk}. To distinguish the data sets corresponding to different values of \protect$W\protect$, both the data and $b$- CGC model (represented by the solid line) predictions are multiplied by a factor of \protect$10^n\protect$, where \protect$n=0,1,2,3,4\protect$, as specified in the plot. }   
    \label{photodsdt}
\end{figure}

In Fig. \ref{photodsdt}, we present the differential scattering cross-section as a function of the momentum transfer $|t|$ at different center-of-mass energies $W$. The predictions are found to be in satisfactory agreement with the CMS data \cite{CMS:2019awk}. In order to separate each data set for different $W$ from the others, the data and model results are multiplied by a factor of $10^n$, with $n=0,1,2,3,4$ for $W =92.6, 35.6, 59.2, 108, 176$ GeV values, respectively.  We also compare our results with the phenomenological Regge inspired exponential fit of the form $A e^{-b t + c t^2}$ in the range $0.025 < |t| < 0.5$ GeV$^2$. For the integrated rapidity bin, the fit yields $b = 9.2 \pm 0.7$ (stat) GeV$^{-2}$ and $c = 4.6 \pm 1.6$ (stat) GeV$^{-4}$ \cite{CMS:2019awk}. The Regge-inspired fit also reproduces the overall trend of the experimental data.

\begin{figure}
 \centering
    \includegraphics[width=0.44\linewidth]{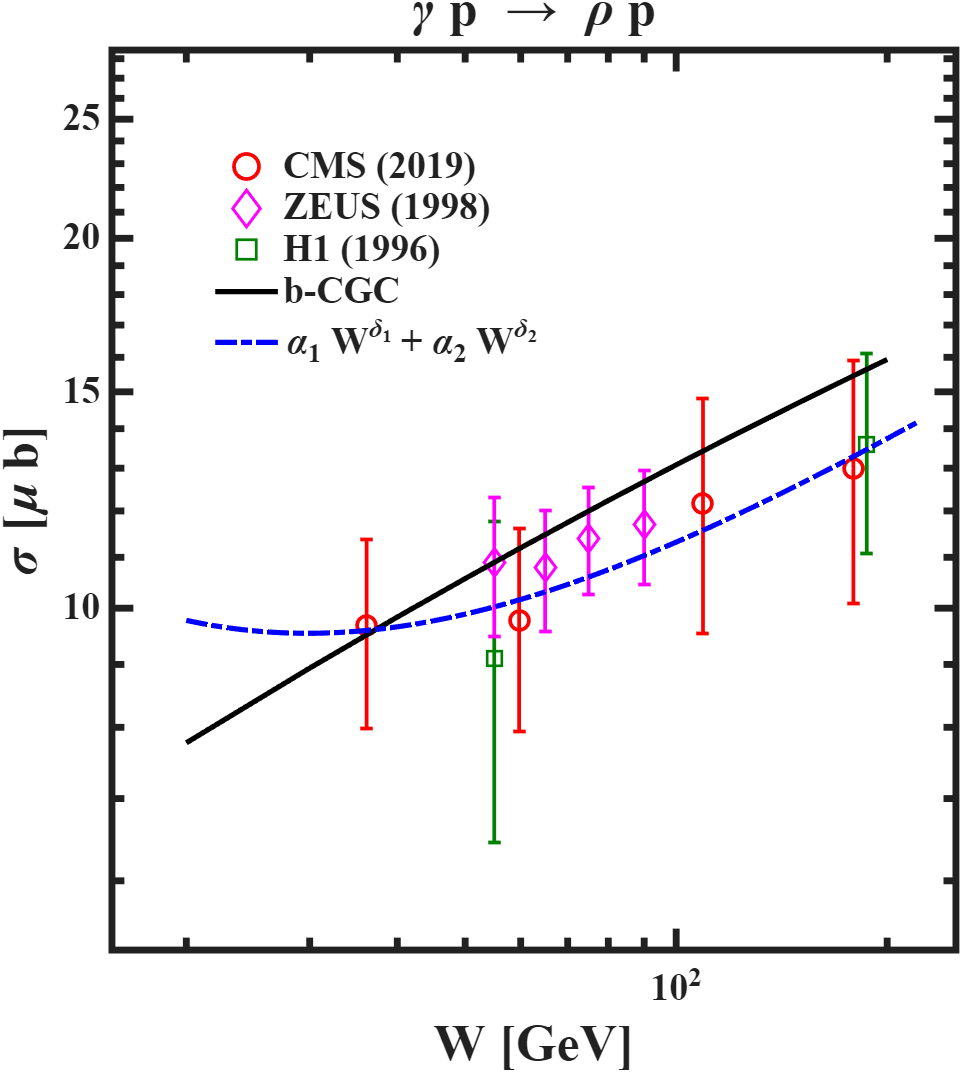}
   \caption{Total scattering cross section as a function of $W$ for $\rho$-meson photoproduction, compared with the H1, ZEUS and CMS data \cite{H1:1996prv,ZEUS:1997rof,CMS:2019awk}. The solid line represents the predictions of the $b$-CGC model, while the dashed line indicates the predictions from the STARlight Monte Carlo simulation-based fit \cite{Klein:2016yzr}.}
    \label{photosigma}
\end{figure}

In Fig. \ref{photosigma}, we present the energy dependence of the exclusive $\rho$ photoproduction cross-section, $\sigma(\gamma p \rightarrow \rho p)$, as a function of $W$. A satisfactory description of predictions are obtained when compared with the available experimental measurements from H1, ZEUS, and CMS collaborations \cite{H1:1996prv,ZEUS:1997rof,CMS:2019awk} over the considered energy range. The observed increase of the cross-section with $W$ is a consequence of the rapid growth of the gluon density at small Bjorken-$x$, which enhances the interaction probability of the color dipole with the proton. For comparison, we also compared with the prediction from the STARlight Monte Carlo simulation based parametrization, $ \sigma(W)=\alpha_1 W^{\delta_1}+\alpha_2 W^{\delta_2}, $ where the first term corresponds to the Pomeron exchange, while the second term represents the meson exchange contribution. The exponents were fixed to the CMS  data, $\delta_1=-0.81$ and $\delta_2=0.36$, while the coefficients $\alpha_1$ and $\alpha_2$ were obtained from a fit to the experimental data \cite{CMS:2019awk}. The Regge parametrization also reproduces the general trend of the experimental data, exhibiting a power-like rise with increasing energy. However, in contrast to the Regge fit, the $b$-CGC model provides a QCD-motivated description by incorporating gluon saturation effects and the transverse spatial structure of the proton through the impact-parameter dependence of the dipole amplitude.

Ultra-peripheral collisions (UPCs) of hadrons provides the ground to investigate photon-induced interactions at high energies. In such collisions, the impact parameter is larger than the sum of the radii of the colliding hadrons, suppressing strong hadronic interactions while allowing electromagnetic interactions to occur through the exchange of quasi-real photons $Q^2\approx0$. Consequently, one of the protons acts as a source of photons which can interact with the other proton, leading to the exclusive production of vector mesons.

The rapidity distribution of exclusive vector meson production in ultraperipheral $p-p$ collisions is determined by the convolution of the photon flux emitted by colliding protons with the photon-proton photoproduction cross-section. The differential cross-section for the exclusive production of vector meson in $p-p$ UPCs then can be expressed as 
\begin{equation}
\frac{d\sigma \left[ pp \rightarrow p \otimes V \otimes p \right]}
     {dy}
= \left( k^{+}\frac{dn}{dk^{+}} \right) \sigma^{\gamma p \rightarrow V p}(W^{+}) +\left(
k^{-}\frac{dn}{dk^{-}}
\right)
\sigma^{\gamma p \rightarrow V p}(W^{-})\,.
\label{rapidity_rho}
\end{equation}
The two terms correspond to the cases in which either
of the colliding proton acts as the photon emitter and the other as the target. The photon energies are related to the meson rapidity through $k^{\pm} = \frac{M_V}{2} e^{\pm y}$, and the corresponding photon-proton center-of-mass energies are given by
$W_{\pm}^{2}=2k^{\pm}\sqrt{s}$. The term $dn/dk $, denotes the equivalent photon flux associated with the proton expressed as 
\begin{equation}
\frac{dn}{dk} = \frac{\alpha_{\mathrm{em}}}{2\pi k} \left[ 1+\left(1-\frac{2k}{\sqrt{s}}\right)^2 \right] \left( \ln\Omega -\frac{11}{6} +\frac{3}{\Omega} -\frac{3}{2\Omega^2} +\frac{1}{3\Omega^3} \right), \label{eq:photon_flux} \end{equation}
where $\Omega = 1 + \frac{0.71}{Q_{\rm min}^{2}}$ with $Q_{\rm min}^{2} =\frac{k^{2}}{\gamma_{L}^{2}}$, and $\gamma_{L}=\frac{\sqrt{s}}{2M_{p}}$ represents the Lorentz boost factor with $M_{p}$ as proton mass.

\begin{figure}
\centering
      \includegraphics[width=0.43\linewidth]{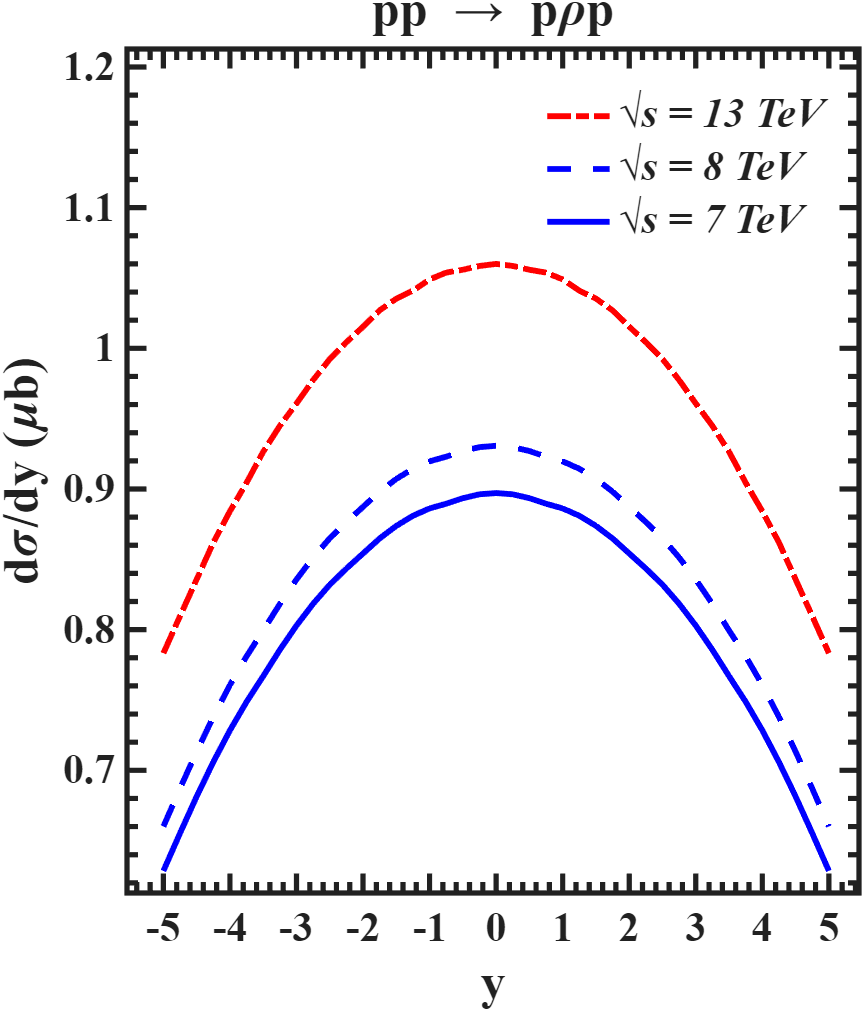}
       \includegraphics[width=0.437\linewidth]{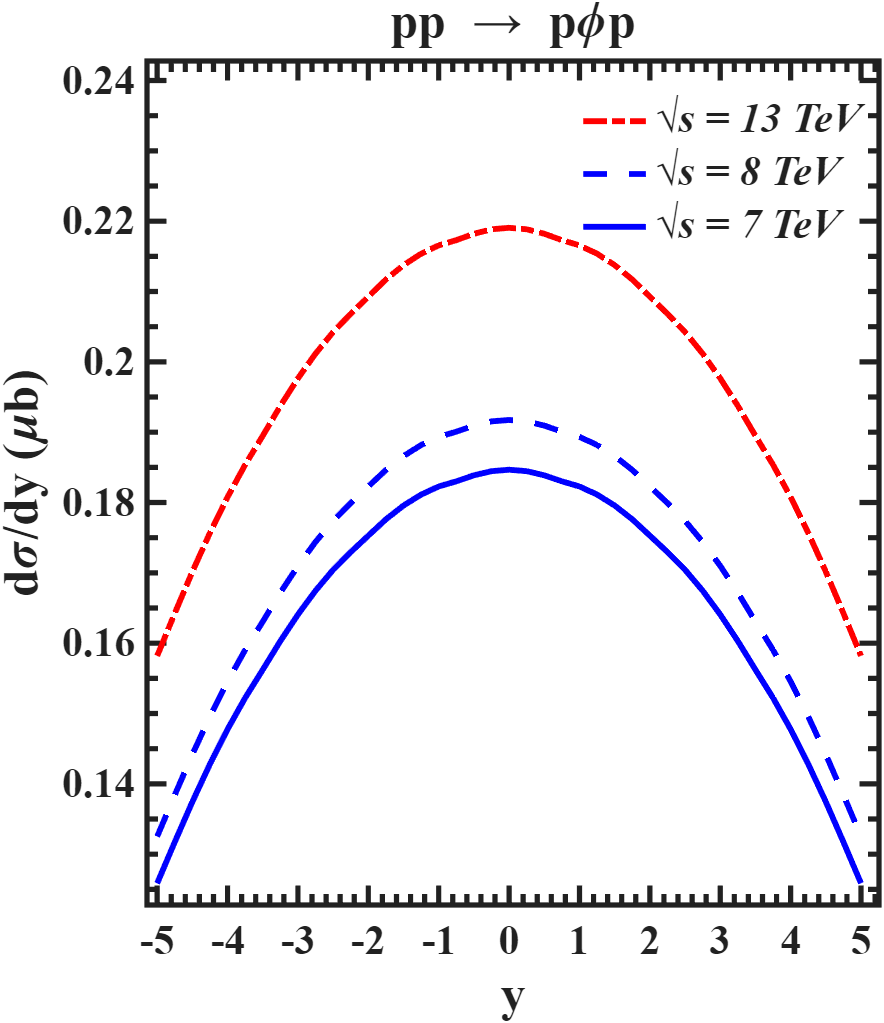}
       \caption{Rapidity distribution for the exclusive photoproduction of $\rho$ and $\phi$ meson in $\mathrm{p}$-$\mathrm{p}$ collisions at $\sqrt{s}$= 7, 8, 13 TeV in $b$-CGC model.}
    \label{pp}
\end{figure}

The photon–proton interaction provides a crucial input for the description of vector meson production in UPCs. Employing the photoproduction cross-sections calculated within the $b$-dipole framework, we further investigate exclusive $\rho$ and $\phi$ meson production in proton–proton collisions at LHC energies. The predictions for the rapidity distributions for the exclusive photoproduction of $\rho$ and $\phi$ meson in $\mathrm{p}$-$\mathrm{p}$ collisions at $\sqrt{s}=7,\,8,\,13$ TeV are presented in Fig. \ref{pp}.

In view of the above results, we conclude  that impact parameter dependent dipole model in conjunction with the holographic light wavefunctions give  the simultaneous description of the $\rho$ and $\phi$ mesons electroproduction, photoproduction, and rapidity distribution in diffractive exclusive processes. The significance of the LFWFs is reflected in their ability to describe experimental observables using a common set of parameters in both impact-parameter independent and  dependent dipole model approaches, yielding satisfactory agreement with the data over a wide range of kinematics.
The results show that exclusive vector-meson production probes both the strength of the proton's gluon distribution and its distribution across the transverse plane. In the dipole picture, the dipole size determines the resolution at which the gluon field is probed, while the impact-parameter dependence of the scattering amplitude encodes the transverse profile of the interaction. The description of both $\rho$ and $\phi$ production therefore tests whether this account of the proton's gluon structure remains consistent for different meson wave functions. Within the kinematic range studied, our results provide a unified description of how that structure enters in the exclusive high energy scattering processes.

\section{Summary and Conclusion}

In this work, we have investigated the exclusive production of $\rho$ and $\phi$ mesons within the color dipole formalism, employing an impact-parameter-dependent dipole model. We calculate both the total and differential cross-sections using AdS/QCD-motivated holographic light-front wavefunctions for the vector mesons. The model parameters are adopted from the $b$-CGC fit to the combined H1 and ZEUS data from the HERA collider \cite{Rezaeian:2013tka}. The color dipole framework naturally incorporates small-$x$ saturation dynamics and accounts for the transverse spatial structure of the proton through the impact-parameter dependence of the dipole scattering amplitude. We also analyze the ratio of longitudinal to transverse cross-sections, $R = {\sigma_L}/{\sigma_T}$ for $\rho$ and $\phi$ meson production, as well as the ratio of vector meson cross-section for $\rho$ to $\phi$ electroproduction data. 

Furthermore, we provide predictions for the photoproduction cross-sections and rapidity distributions of the differential scattering cross-sections for $\rho$ and $\phi$ mesons in proton-proton ultraperipheral collisions (UPCs) at center-of-mass energies $\sqrt{s}=7, \, 8$, and $13$ TeV.  Our results for photoproduction are found to be in good agreement with the available ZEUS and H1 measurements at HERA, along with the recent CMS data, over a broad range of momentum transfer $|t|$. This agreement demonstrates that the combination of the impact-parameter-dependent dipole model with holographic light-front wavefunctions provides a consistent and reliable framework for describing exclusive vector meson production across a wide range of kinematic regimes.

The results further demonstrate that exclusive vector-meson production probes both the strength of the proton's gluon distribution and its transverse spatial structure. The dipole size in the dipole model determines the resolution at which the gluon field is probed, while the impact-parameter dependence of the scattering amplitude encodes the transverse profile of the interaction. A simultaneous description of both $\rho$ and $\phi$ meson production therefore provides a test of the consistency of the proton's gluon structure across different meson wave functions.

As a future extension, we plan to investigate the applicability of the $b$-CGC model to exclusive vector-meson production in proton–nucleus and nucleus–nucleus collisions. These studies will provide further insight into the role of saturation effects and nuclear modifications of the gluon distribution, extending the present analysis to nuclear targets and a broader range of collision systems.

\bibliography{biblio}

\end{document}